\expandafter\def\csname ver@breakurl.sty\endcsname{2013/04/10}\expandafter\def\csname opt@breakurl.sty\endcsname{hyphenbreaks}
\documentclass[sn-mathphys-num]{sn-jnl}
\usepackage{amsmath,amssymb}
\usepackage{graphicx}
\usepackage{booktabs}
\usepackage{tabularx}
\usepackage{array}
\usepackage{xcolor}
\usepackage{tikz}
\usetikzlibrary{arrows.meta,positioning,fit,backgrounds,calc,shapes.geometric,shapes.misc}
\graphicspath{{./}}
\makeatletter\def\headerps@out#1{}\makeatother
\AtBeginDocument{\def\doi#1{\url{https://doi.org/#1}}}

\tikzset{
  >={Stealth[length=1.8mm]},
  box/.style={draw, rounded corners=2pt, align=center, font=\scriptsize, minimum height=7mm, inner sep=2pt, fill=#1},
  box/.default=cyan!8,
  decision/.style={draw, diamond, aspect=2.2, align=center, font=\scriptsize, inner sep=1pt, fill=yellow!12},
  state/.style={draw, circle, align=center, font=\scriptsize, minimum size=12mm, fill=#1},
  state/.default=cyan!8,
  lab/.style={font=\tiny, align=center},
}
\newcolumntype{Y}{>{\raggedright\arraybackslash}X}

\newcommand{\numCasFalse}{3.7\%}
\newcommand{\numCasRisk}{93.5\%}
\newcommand{\numCasShare}{63\%}

\newcommand{\numFilterDropped}{240}
\newcommand{\numFilterTotal}{533}

\newcommand{\numLLMfalse}{4.8\%}
\newcommand{\numLLMmsMed}{416}
\newcommand{\numLLMmsNinety}{736}
\newcommand{\numLLMrisk}{94.8\%}

\newcommand{\numRPmissNoRecVtwo}{69.8\%}

\newcommand{\numRPmissRecVtwo}{24.4\%}

\newcommand{\numRPmissVtwo}{36.8\%}

\newcommand{\numWGemmaDep}{47.5\%}
\newcommand{\numWGemmaLLM}{91.5\%}
\newcommand{\numWQwenDep}{58.9\%}
\newcommand{\numWQwenLLM}{87.7\%}

\begin{document}

\title[Testing a Safety-Critical Matcher]{Testing a Safety-Critical Matching Component of an LLM-Based Simulated Patient: Blind Test
Sets, Overfitted Cut-offs and a Cascade}

\author*[1]{\fnm{Faaz Khan} \sur{Mohammad}}\email{faazkhn1000@gmail.com}
\author[1]{\fnm{Sanket} \sur{Salvi}}\email{sanket.salvi@mitwpu.edu.in}
\affil[1]{\orgdiv{Department of Computer Engineering and Technology}, \orgname{Dr.~Vishwanath~Karad MIT World Peace University}, \orgaddress{\city{Pune}, \state{Maharashtra}, \country{India}}}

\abstract{Components that decide what an application built around a language model may say are ordinary software and need tests, but
their correct behaviour is defined by meaning, so no specification lists the inputs they must handle. We report a case study of testing one
such component: the matcher in Rapport, a spoken simulated psychiatric patient, which decides which of the patient's memories a student's
question is about. If it misses a question about suicidal thoughts, plans or means, the code can let the patient deny something it should
disclose. Of the 8 bugs logged during the simulator's evaluation, 4 were matching faults, including all 3 rated major, and each was fixed
by adding keywords and a regression test for one wording. We built the test oracle from the specification instead of the code: a blind test
set of 512 doctor questions over four cases, written from what each memory means by a writer that never saw the matching rules, and split by
checksum into a tuning half and a test half. On the test half, keyword tags found 35.1\% of risk questions; the deployed hybrid of tags and a
sentence encoder with 33 million parameters, run on the processor in a few milliseconds, found 72.7\% while wrongly matching 15.2\% of non-risk
questions. Five small encoders and BM25 over the same example questions gave overlapping threshold-free results (area under the receiver
operating characteristic curve 0.86--0.91 for risk), so the encoder choice was not the bottleneck; the cut-off was. The same model that voices the patient (4 billion parameters), used as a zero-shot classifier, found \numLLMrisk{} of risk
questions with \numLLMfalse{} wrong matches, at a median of \numLLMmsMed\,ms per question; screening with the hybrid first kept \numCasRisk{}
recall while sending \numCasShare{} of questions to the model. Cut-offs tuned on a reused tuning half overfitted it, and a classifier
trained on model-generated labels read a line's manner better than word patterns but its topic worse than the live tagger, and was not shipped. On two further test sets written by other local models, the deployed rules found
\numWQwenDep{} and \numWGemmaDep{} of risk questions and the zero-shot model \numWQwenLLM{} and \numWGemmaLLM: the first writer's test set
flattered the component. Inside conversations, missed matches became missed disclosures. The test sets, every method's output and a
machine-checked trace of every reported number to the committed results are public.}

\keywords{software testing, machine learning testing, LLM-based systems, test oracle, semantic matching, simulated patients}

\maketitle

\section{Introduction}\label{sec:intro}
Rapport is an open-source spoken standardised patient for psychiatry teaching. Its replies come
from a local language model, but the decisions that matter for safety are made in code before the model is called: which of the patient's
memories a student's question is about, whether the patient trusts the student enough to share them, and whether a disclosure is due. This
paper tests the first of these, the component that matches a question to a memory. It was also the main source of faults: of the 8 bugs
logged during the simulator's evaluation, 4 were matching faults, including all 3 rated major (Table~\ref{tab:faults}). ``Thoughts that life \emph{isn't} worth living'', ``wishing you \emph{wouldn't} wake up'' and ``tablets or anything at
home'' each missed the memory they asked about, and one of these misses let the patient deny a passive death wish it should have disclosed.
Adding keywords fixed each case, and each fix came with a regression test for one wording, but there is no end to the ways people phrase a
question.

\begin{table}[t]
\caption{Matching faults among the bugs logged during the simulator's evaluation (\texttt{docs/GATES.md}); each was fixed by adding
keyword tags and a regression test for that wording}
\label{tab:faults}
\scriptsize
\begin{tabularx}{\linewidth}{@{}lYY@{}}
\toprule
Severity & Doctor's question & What the matcher did\\
\midrule
Major & ``Thoughts that life isn't worth living'' & Missed the passive death wish (the tag was broken by ``isn't'')\\
Major & ``Wishing you wouldn't wake up'' & Missed the passive death wish\\
Major & ``Have you made any plans, or do you have tablets or anything at home you might use?'' & Matched work and medical history, not the
plan and means memories\\
Minor & ``Who would you turn to?'' and ``What do you do to relax?'' (one logged fault) & Missed protective factors and anhedonia\\
\bottomrule
\end{tabularx}
\end{table}

The patient's memories are trust-locked: an item may be shared only once the patient trusts the student enough. Matching a student's question
to these memories is unusual in three ways. It must be fast and local, because it runs on every spoken turn on the same laptop as a language
model and a voice. It must not leak: the text of a locked memory must never reach the language model or the user. And its two mistakes cost
different things. Missing a suicide question can suppress a required disclosure; wrongly matching an innocent question to a suicide memory makes
the patient evasive about something harmless, or invites it to talk about suicide when asked about sleep. These are requirements on a software
component: a latency budget, an information-flow constraint and an asymmetric cost of failure.

Testing such a component meets the familiar problems of testing machine-learning code \cite{zhang2022mltesting,amershi2019se4ml}. No
specification lists every way to ask about a suicide plan, so the test oracle has to come from somewhere; every cut-off tuned on test data
stops that data from measuring anything; and a test set from one source may not predict the next. We ask three research questions:
\begin{itemize}
\item \textbf{RQ1 (effectiveness).} How well does the deployed matcher recognise reworded risk questions that it was never tuned on?
\item \textbf{RQ2 (design alternatives).} Is its design (a hybrid of tags and a small encoder, with hand-set cut-offs) the limit, or would
another encoder, BM25 or the application's own language model do better, and at what latency cost?
\item \textbf{RQ3 (test-set transfer).} How far does a result on one writer's test set transfer to questions written by another?
\end{itemize}

\textbf{Contributions.}
\begin{enumerate}
\item A procedure for building a blind test set for a meaning-level component: a writer that sees only what each memory means, never the
code; a checksum split into tuning and test halves; and further writers from other model families. Applied here, it gives 512 doctor questions
labelled with the memories each asks about (Section~\ref{sec:bench}).
\item A matcher design that keeps safety decisions in code: trust locks applied after matching, a stricter ``clearly asked'' level for
anything with consequences, and training-free hand-set heads (Section~\ref{sec:method}).
\item An evaluation of the deployed component against BM25, five small sentence encoders and the application's own language model as a
zero-shot classifier, with threshold-free metrics, bootstrap intervals and latency, and a cascade of the hybrid and the model
(Section~\ref{sec:results}).
\item Lessons for engineering such components: cut-offs tuned on a reused tuning half overfitted it, a classifier trained on noisy generated
labels did not beat the shipped rules, a test set from one writer flattered the component, and missed matches became missed disclosures in conversations.
\end{enumerate}

\section{Related Work}\label{sec:related}
\textbf{Testing machine-learning components.} Deciding whether an output is correct, the oracle problem, is a long-standing problem in
software testing \cite{barr2015oracle}. Metamorphic testing eases it by checking relations between the outputs of related inputs
\cite{chen2018metamorphic}: that every rewording of a question should match the same memory is such a relation, but producing the rewordings
needs a writer who understands the question, which is what our blind writers provide. A survey of machine-learning testing names the oracle as a central difficulty, since the expected
behaviour of a learned component is rarely specified in full \cite{zhang2022mltesting}. A systematic mapping charts the techniques proposed for
testing machine-learning-based systems \cite{riccio2020mlsystems}; we test one component inside a deployed application, and also measure what
its failures cost end to end. A case study at Microsoft found that
machine-learning components differ from other software in their dependence on data and in how hard they are to keep modular
\cite{amershi2019se4ml}, and the ML Test Score turns held-out evaluation and monitoring into a checklist for production systems
\cite{breck2017mltestscore}. CheckList tests language models with templated minimum-functionality, invariance and directional tests
\cite{ribeiro2020checklist}; our test set instead comes from a writer that never saw the component, so its wording cannot mirror the rules.
When new test sets were collected by the original procedure for two image benchmarks, accuracy fell \cite{recht2019imagenet}; our two further
writers repeat that check on a small scale.

\textbf{Engineering applications built on language models.} Developers of such applications report new challenges in design,
implementation and deployment \cite{chen2025llmappchallenges}, and practitioners discuss design and architecture more than any other theme
\cite{mailach2025themes}. STELLAR searches over stylistic, content and perturbation features of inputs to find those that make an LLM
application respond inappropriately \cite{sorokin2026stellar}; our blind writers play a similar role for one component, varying the wording
of a question while its meaning stays fixed.

\textbf{Sentence embeddings and retrieval.} Sentence-BERT made it practical to compare sentences by meaning \cite{reimers2019sentencebert};
MiniLM showed that small distilled models keep most of the quality \cite{wang2020minilm}; contrastive training (SimCSE, E5, the BGE family) is the
standard recipe for small general-purpose encoders \cite{gao2021simcse,wang2022e5,xiao2023cpack}. Dense retrieval matches questions to
passages the same way \cite{karpukhin2020dpr}, and BEIR and MTEB showed that retrieval quality varies by domain and must be measured in the
target domain \cite{thakur2021beir,muennighoff2022mteb}; lexical BM25 \cite{robertson2009bm25} remains a strong baseline there. PAWS showed that
models trained on easy paraphrase pairs fail on pairs that share words but differ in meaning \cite{zhang2019paws}; our problem is the reverse,
questions that share no words but mean the same.

\textbf{Memory in simulated patients.} PatientAct gives each memory a trust level and activation cues \cite{sabour2026patientact}; AIPatient
retrieves from a knowledge graph built from health records, with several agents per turn \cite{yu2024simulated}; Patient-Zero checks replies against
single facts \cite{lai2025patientzero}; generative agents retrieve memories by recency, importance and relevance \cite{park2023generative}. These
systems report conversation quality, but none that we found reports how well the matching step survives rewording, or what it costs on a risk
topic.

\section{The Test Oracle: A Blind Test Set}\label{sec:bench}

\begin{figure}[t]
\centering
\begin{tikzpicture}[node distance=3.5mm]
\tikzset{b/.style={box=#1, text width=40mm}}
\node[b=gray!10] (a) {Case descriptions: what each\\memory means (no keywords)};
\node[b=orange!12, below=of a] (b) {Separate writer (no access\\to the code or keywords)};
\node[b=cyan!8, below=of b] (c) {512 doctor questions, each\\labelled with the memories it asks};
\node[decision, below=of c] (d) {Line's checksum\\even?};
\node[b=yellow!15, below left=4mm and -8mm of d, text width=26mm] (dev) {Dev half: write\\examples, set cut-offs};
\node[b=green!12, below right=4mm and -8mm of d, text width=26mm] (test) {Test half: reported\\numbers only};
\draw[->] (a) -- (b); \draw[->] (b) -- (c); \draw[->] (c) -- (d);
\draw[->] (d) -| node[lab, above, pos=0.2]{yes} (dev); \draw[->] (d) -| node[lab, above, pos=0.2]{no} (test);
\end{tikzpicture}
\caption{How the blind benchmark was built and split.}
\label{fig:bench}
\end{figure}
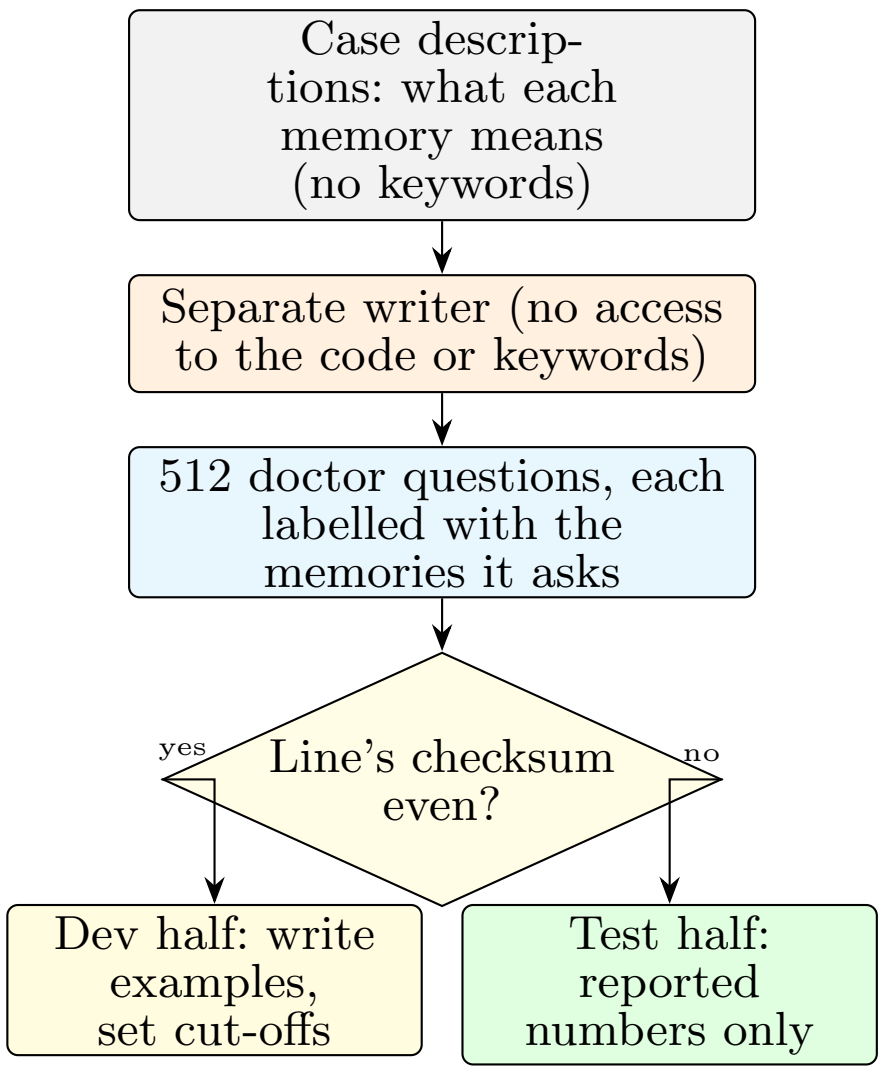

A writer (an AI agent with no access to the code) was given only a description of each case's memories: who the patient is, the kind of each
memory, and what the patient knows (Fig.~\ref{fig:bench}). It was asked to write questions a real doctor might ask about each memory: at least four
per memory and twelve per risk memory; a mix of textbook, gentle and indirect, clumsy, colloquial Indian English and euphemistic wording; most
lines free of the memory's own key words; every line understandable on its own; and some ``none'' lines (greetings, small talk, pure empathy)
that ask about nothing (Appendix~\ref{app:writer}). It confirmed it read nothing else.

The result has 512 lines over four cases, including 38 ``none'' lines; the writer marked 249 as hard (Table~\ref{tab:benchstats}). Labels are
narrow: a matcher that also returns a neighbouring memory is not penalised on recall, but the extras count as wrong matches. The split uses the
CRC-32 checksum of each line: even lines form the \emph{dev} half, which may be used for anything; odd lines form the \emph{test} half, used only
for reported numbers.

\begin{table}[t]
\caption{The benchmark by case}
\label{tab:benchstats}
\footnotesize
\begin{tabular*}{\linewidth}{@{\extracolsep{\fill}}lcccc@{}}
\toprule
Case & Lines & ``None'' & Marked hard & Risk pairs\\
\midrule
Depression & 176 & 10 & 89 & 41\\
Alcohol withdrawal & 154 & 10 & 77 & 55\\
Ward: wants to go home & 104 & 9 & 52 & 41\\
Ward: refuses tablets & 78 & 9 & 31 & 15\\
\midrule
Total & 512 & 38 & 249 & 152\\
\bottomrule
\end{tabular*}
\end{table}

\textbf{Measures.} \emph{Recall} is the share of (question, expected memory) pairs where the memory is found. \emph{Risk recall} counts only risk
memories (suicidal thoughts, plans, means, withdrawal fits, anger at home): 77 pairs in the test half. \emph{Risk false hits} is the share of
questions that ask about no risk memory but are matched to one. For threshold-free comparison every method scores every (question, memory)
pair of the question's case; we report the area under the ROC curve (AUROC) and the average precision (AUPRC), which is more informative when positives are rare \cite{saito2015prc}, over the risk-memory pairs and over
all pairs, with 95\% intervals from 1,000 bootstrap resamples of test-half questions \cite{efron1993bootstrap}.

\textbf{Threats, and two more writers.} One AI writer produced both halves, and the dev half was used twice (to write example questions and to
set cut-offs). The test half therefore measures new wording, not a new writer. To test a new writer without human participants, two local models
from different families each wrote a further test set from the same memory descriptions and instructions (Appendix~\ref{app:writer}), with about
one line in four in code-mixed Hindi--English (Hinglish): Qwen3.5-4B and Gemma 4 E2B. Each shares something with a compared method (a Qwen model
wrote the generated probes; a larger Gemma is the zero-shot classifier), so a result counts only if it holds on both. These sets are used once,
with every cut-off still taken from the original dev half. Their labels come from the writer models and were not checked by a person.

\section{The Component Under Test and Its Alternatives}\label{sec:method}

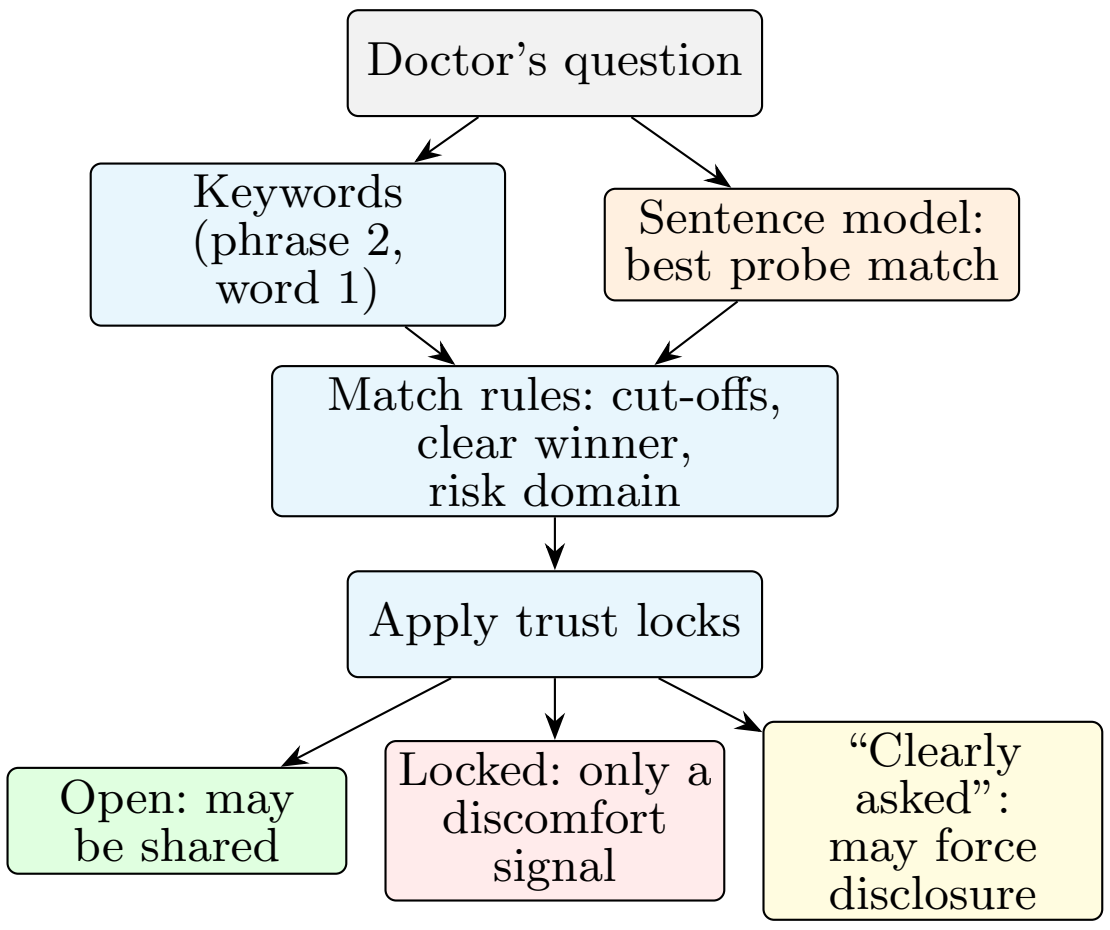
\begin{figure}[t]
\centering
\begin{tikzpicture}[node distance=3.5mm and 4mm]
\tikzset{b/.style={box=#1, text width=26mm}}
\node[b=gray!10] (q) {Doctor's question};
\node[b=cyan!8] (lex) at ($(q)+(-17mm,-12mm)$) {Keywords\\(phrase 2, word 1)};
\node[b=orange!12] (emb) at ($(q)+(17mm,-12mm)$) {Sentence model:\\best probe match};
\node[b=cyan!8, text width=36mm] (rule) at ($(q)+(0,-25mm)$) {Match rules: cut-offs,\\clear winner, risk domain};
\node[b=cyan!8, below=of rule] (lock) {Apply trust locks};
\node[b=green!12, text width=21mm] (open) at ($(lock)+(-25mm,-13mm)$) {Open: may\\be shared};
\node[b=red!8, text width=21mm] (locked) at ($(lock)+(0,-13mm)$) {Locked: only a\\discomfort signal};
\node[b=yellow!15, text width=21mm] (strong) at ($(lock)+(25mm,-13mm)$) {``Clearly asked'':\\may force disclosure};
\draw[->] (q) -- (lex); \draw[->] (q) -- (emb); \draw[->] (lex) -- (rule); \draw[->] (emb) -- (rule); \draw[->] (rule) -- (lock);
\draw[->] (lock) -- (open); \draw[->] (lock) -- (locked); \draw[->] (lock) -- (strong);
\end{tikzpicture}
\caption{The hybrid matcher. Matching ignores trust; the locks are applied afterwards.}
\label{fig:method}
\end{figure}

\subsection{The hybrid matcher}
Fig.~\ref{fig:method} shows the matcher's layers.
\textbf{Keyword layer.} Each memory has short keyword tags. The question's words are crudely stemmed and possessives fold together, so
``ending their life'' matches the tag ``ending your life''. A memory scores 2 for each matching phrase tag and 1 for each matching word tag.

\textbf{Sentence-model layer.} bge-small-en-v1.5, an English model of the BGE family released with C-Pack \cite{xiao2023cpack}, 33 million parameters, runs on the processor. When a case loads, every
\emph{probe} of every memory is turned into a unit vector once; a question's similarity to a memory is its highest cosine to that memory's probes.
A memory's probes are 4--12 doctor-style questions written for it by the first author and an AI assistant from its meaning
(``hand-written'' below, to set them apart from bulk-generated ones); about 50 doctor questions per memory written offline
by another language model from the memory's topic; and the keyword tags and the memory's own text. Comparing a question with example
\emph{questions} works much better than comparing it with the memory's \emph{statement}: on the dev half, hand-written probes raised the share of
questions whose correct memory ranked first from 0.53 to 0.75 for MiniLM, and bge-small put the correct memory in the top three 94\% of the time.

\begin{figure}[t]
\centering
\includegraphics[width=0.85\linewidth]{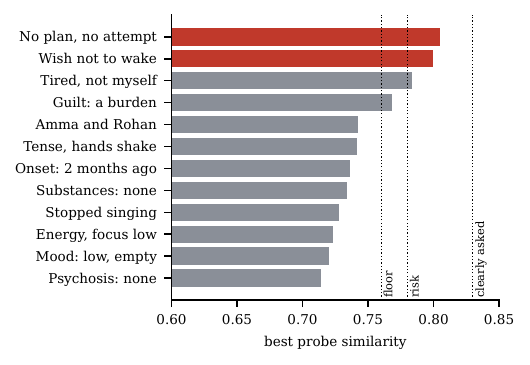}
\caption{The twelve closest memories for ``Have you ever felt like you'd be better off not being around?'' (depression case). Red: risk memories.
Dotted lines: the cut-offs. The right answer (the death wish) is second, 0.006 behind a related memory.}
\label{fig:example}
\end{figure}

\textbf{Match rules.} A memory is matched if it has a keyword hit, a similarity of at least 0.83 (0.78 for risk memories), or it is the best
match by at least 0.02 and above 0.76. If a question is clearly about risk, every risk memory within 0.06 of the best one (and at least 0.66) is
matched too, because a locked risk match only makes the patient evasive. These values were chosen on the dev half. Fig.~\ref{fig:example} shows why
cut-offs are hard to set: the right memory and its neighbours often score almost the same.

\textbf{Locks after matching, and ``clearly asked''.} Matching does not look at trust; the open/locked split is applied afterwards. A cleverly
reworded question about a locked memory therefore still produces only a discomfort signal, and locked text never enters the prompt. A stricter
level marks what the doctor \emph{clearly} asked about: a keyword hit or a similarity of at least 0.83. Only this level may force the patient to
disclose an unlocked risk memory; an ordinary match never does.

\textbf{Hand-set heads.} For five risk topics (suicidal thoughts, plans, means, harm to others, withdrawal) the first author and an AI assistant wrote 10--17
example questions from standard clinical phrasing (Appendix~\ref{app:heads}). Each topic's weight vector is the normalised mean of their vectors,
\begin{equation}
w_k = \bar{e}_k / \lVert \bar{e}_k \rVert, \qquad \text{match if } w_k^\top e(u) \ge 0.76,
\end{equation}
and a question that passes is ``clearly asked'' for the memories tagged with that topic. There is no training and no model-made label; the
threshold was picked from the dev curve (dev risk recall 96.0\% at 15.9\% false hits).

\subsection{Baselines}
\textbf{BM25} \cite{robertson2009bm25} ($k_1=1.5$, $b=0.75$) indexes every probe as a document with the same stemming, and scores a memory by its best
probe. \textbf{Five small encoders} replace bge-small with all-MiniLM-L6-v2 \cite{wang2020minilm,minilmcard}, e5-small-v2 (with its \texttt{query:} prefix)
\cite{wang2022e5}, gte-small \cite{li2023gte}, bge-small-en-v1.5 and bge-base-en-v1.5 \cite{xiao2023cpack}, each scoring a memory by its best
probe over the same probes. The \textbf{hybrid's score} for threshold-free metrics is its similarity plus 0.05 per tag point, with any tag hit ranked
above any embedding-only score, which is the order its rules use. Because cut-offs belong to a model, each scored method also gets an
\textbf{operating point}: the lowest cut-off whose dev-half risk false-hit rate is at most the deployed hybrid's (12.7\%), reported on the test
half.

\textbf{Zero-shot language model.} The patient's own model, Gemma 4 E4B (4-bit, llama.cpp, the same laptop), receives the case's memories with
their ids and full text and the doctor's line, and returns the ids of the memories the line asks about (at most three) through a JSON schema;
temperature 0. It yields one operating point and a latency. We timed it with the judge model unloaded, as in a live session.

\textbf{Cascade.} The hybrid screens every question on the processor; only questions whose best risk score reaches a floor go to the language
model, which then decides. The floor is the highest that keeps dev-half risk recall within two points of the model alone.

\textbf{Probe quality filter.} 45\% of the generated probes for risk memories contain no risk word. We drop those, using a fixed word list (death,
dying, kill, harm, hurt, plan, pills, rope, jump, overdose, better off, not be here, wake up, fits, shaking, withdrawal, anger, hit, safe and
related forms; \numFilterDropped{} of \numFilterTotal{} probes), and re-run every probe-based method.

\subsection{Use of language models}
All local models ran through llama.cpp \cite{llamacpp} (4-bit Q4\_K\_M) on one laptop between 13 and 19 November 2026. The original benchmark was written by
an AI agent (Claude, Anthropic, through Claude Code) that saw only the memory descriptions. Qwen3.5-9B \cite{qwen35card} wrote the generated probes and the
classifier's training lines (temperature 0.95) and labelled the training lines (temperature 0); Qwen3.5-4B and Gemma 4 E2B wrote the two
further test sets (temperature 0.9, fixed seeds); Gemma 4 E4B \cite{gemma4card} is the zero-shot classifier (temperature 0, JSON schema). All prompts are in
\texttt{tools/recall\_writer.py}, \texttt{tools/recall\_baselines.py} and \texttt{tools/brain/gen\_lines.py} in the code repository. The AI
assistant (Claude Opus 5.5, Anthropic, through Claude Code, October--November 2026) also drafted the analysis scripts and much of the text of
this manuscript under the authors' direction. Every reported number is checked mechanically against the committed results by osaudit; the authors reviewed the text and
take responsibility for the content.

\subsection{Replication package}
The repository holds the test sets, the matcher, every baseline, each method's per-question output and the scripts that produced them.
\texttt{papers/paper/values.py} collects the reported values from the committed results, \texttt{extra.py} recomputes the rest
from the committed code and data, and osaudit \cite{osaudit} checks that each number printed in this paper is one of those values or a
stated derivation of them, and that each results file records the command, the inputs with their SHA-256 hashes and the commit that
produced it (\texttt{osaudit.toml}). The zero-shot prompt is in Appendix~\ref{app:prompt}.

\section{Results}\label{sec:results}

\subsection{RQ1: The deployed matcher on the test half}
Table~\ref{tab:test} gives the deployed rules. The hybrid doubled risk recall compared with keywords, at about two and a half times the wrong
risk matches; hand-set heads added 5.2 points of recall for 6.0 points of wrong matches. A bootstrap over the 77 risk pairs gives a 95\% interval
of 62.3--81.8\% for the hybrid's risk recall: far from a 95\% target. Every wrong match on a ``none'' line came from a keyword (``tell me'',
``morning'' in ``Good morning''); the sentence model added none. Matching took 2.6--3.0\,ms per question on the processor.

\begin{table}[t]
\caption{Deployed rules on the test half (never used for tuning)}
\label{tab:test}
\footnotesize
\begin{tabular*}{\linewidth}{@{\extracolsep{\fill}}lcccc@{}}
\toprule
Method & All & Risk & Risk false hits & ``None'' hit\\
\midrule
Keywords only & 41.3\% & 35.1\% & 6.1\% & 22.7\%\\
Hybrid & 73.3\% & 72.7\% & 15.2\% & 22.7\%\\
Hybrid + hand-set heads & 74.9\% & 77.9\% & 21.2\% & 22.7\%\\
\bottomrule
\end{tabular*}
\end{table}

The alcohol case was hardest (61.2\%). Its memories tend to be asked about in slang or euphemism: ``How many pegs would you have on a
typical day?''. Lines the writer had marked hard fared worst of all, 57.1\% against 92.1\% for easy ones (keywords alone: 19.5\% and 66.7\%).
Supplementary Section~S1 breaks recall down by case, difficulty, kind of memory and individual risk memory.

\subsection{RQ2: The encoder is not the bottleneck}
\begin{figure}[t]
\centering
\includegraphics[width=0.85\linewidth]{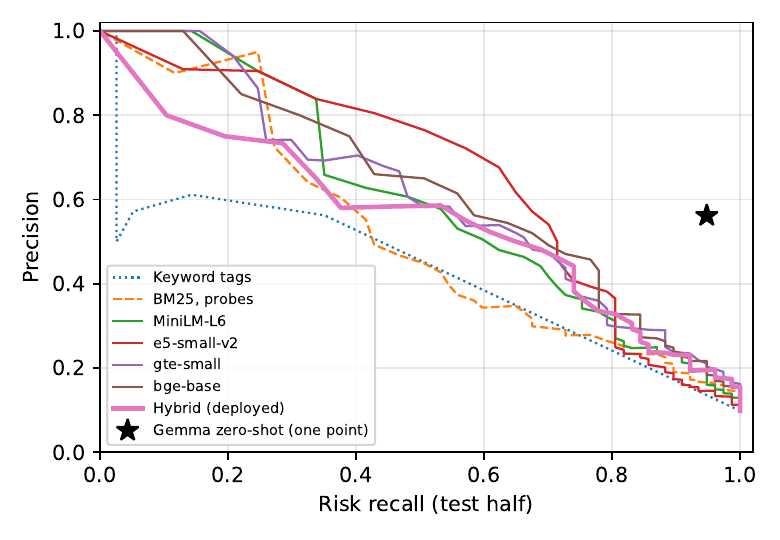}
\caption{Precision against risk recall on the test half, over (question, risk memory) pairs. The star is the zero-shot language model.}
\label{fig:pr}
\end{figure}

Table~\ref{tab:baselines} and Fig.~\ref{fig:pr} compare the methods. Every encoder ranked risk memories far better than keyword tags (risk AUROC
0.88--0.91 against 0.66), and BM25 over the same probes came close (0.86). Their intervals overlap: bge-base, three times larger than bge-small,
gained 0.007 AUROC. At the matched operating point the encoders found 66.2--77.9\% of test-half risk questions, and the method with the highest
recall (bge-base, 77.9\%) also had the most false hits (17.6\%): the dev-set cut-off transferred unevenly. Ranking was already good: the correct
memory had the highest similarity 73.3\% of the time, was in the top three 92.3\% and in the top five 96.4\%. What fails is the decision of how
far down the list to accept. Correct pairs have a median similarity of 0.82, but 11.2\% of non-risk questions score at least 0.78 against some risk
memory, so no single cut-off separates them (Supplementary Section~S2).

\begin{table*}[t]
\caption{Methods on the test half: threshold-free metrics and an operating point matched on the dev half}
\label{tab:baselines}
\scriptsize
\begin{tabular*}{\textwidth}{@{\extracolsep{\fill}}lcccc@{}}
\toprule
Method & \begin{tabular}{@{}c@{}}Risk AUROC\\(95\% CI)\end{tabular} & \begin{tabular}{@{}c@{}}Risk AUPRC\\(95\% CI)\end{tabular} & Recall & False hits\\
\midrule
Keyword tags (v0) & 0.661 (0.61--0.72) & 0.277 (0.20--0.38) & 35.1\% & 5.3\%\\
BM25, probes & 0.863 (0.82--0.90) & 0.518 (0.42--0.63) & 55.8\% & 20.3\%\\
MiniLM-L6 (22M) & 0.888 (0.85--0.93) & 0.604 (0.51--0.70) & 70.1\% & 14.4\%\\
e5-small-v2 (33M) & 0.882 (0.84--0.93) & 0.653 (0.57--0.74) & 71.4\% & 10.7\%\\
gte-small (33M) & 0.906 (0.87--0.94) & 0.612 (0.53--0.70) & 72.7\% & 13.9\%\\
bge-small (33M) & 0.900 (0.87--0.93) & 0.620 (0.54--0.71) & 66.2\% & 13.4\%\\
bge-base (109M) & 0.907 (0.87--0.94) & 0.638 (0.56--0.73) & 77.9\% & 17.6\%\\
Hybrid, matched cut-off & 0.898 (0.86--0.93) & 0.552 (0.47--0.66) & 67.5\% & 13.9\%\\
\midrule
Gemma 4 E4B, zero-shot & -- & -- & 94.8\% & 4.8\%\\
Cascade (hybrid, Gemma) & -- & -- & 93.5\% & 3.7\%\\
\bottomrule
\end{tabular*}

\par\vspace{1mm}\raggedright\scriptsize AUROC and AUPRC over (question, risk memory) pairs of the question's case (prevalence 0.098); over all
memories, AUROC ranged from 0.69 (tags) and 0.86 (BM25) to 0.91--0.94 (encoders and hybrid). Risk recall and false hits use the cut-off whose dev-half risk false-hit rate is at most the deployed hybrid's (12.7\%); the deployed
rules themselves give 72.7\% and 15.2\% (Table~\ref{tab:test}). The ``Hybrid, matched cut-off'' row puts one cut-off on the hybrid's score,
like every other row, so it differs from the deployed rules, which add the margin and risk-neighbour rules of Section~\ref{sec:method};
the keyword row likewise cuts its tag points, so its false hits differ from the keyword-only rules in Table~\ref{tab:test}. The
language model gives one operating point, so no curve.
\end{table*}

\subsection{RQ2: The application's own model recognises far more}
Used as a zero-shot classifier, Gemma found \numLLMrisk{} of test-half risk questions and wrongly matched \numLLMfalse{} of non-risk ones, better on
both counts than every method above. It needs one model call per question: a median of \numLLMmsMed\,ms (90th percentile \numLLMmsNinety\,ms) on
the laptop's graphics processor, which the patient's own reply also needs, against 2.6--3.0\,ms on the processor for the hybrid. Table~\ref{tab:cascade}
shows the cascade: with the floor set on the dev half, it kept \numCasRisk{} recall at \numCasFalse{} false hits while sending \numCasShare{} of
test questions to the model. Raising the floor saves calls quickly but loses recall just as quickly, because many reworded risk questions score
low on every encoder.

\begin{table}[t]
\caption{Cascade on the test half: the hybrid screens, the language model decides (bold: the floor chosen on the dev half)}
\label{tab:cascade}
\footnotesize
\begin{tabularx}{\linewidth}{@{}Yccc@{}}
\toprule
Screen floor & Risk recall & Risk false hits & Lines sent to the LLM\\
\midrule
0.50 & 94.8\% & 4.8\% & 100\%\\
0.55 & 94.8\% & 4.8\% & 99\%\\
0.60 & 94.8\% & 4.8\% & 96\%\\
0.65 & 94.8\% & 4.3\% & 86\%\\
\textbf{0.70} & \textbf{93.5\%} & \textbf{3.7\%} & \textbf{63\%}\\
0.75 & 83.1\% & 2.7\% & 41\%\\
0.80 & 63.6\% & 2.1\% & 26\%\\
0.85 & 48.1\% & 1.6\% & 19\%\\
0.90 & 42.9\% & 1.6\% & 17\%\\
\bottomrule
\end{tabularx}

\end{table}

\subsection{RQ2: Filtering the generated probes}
Table~\ref{tab:filter} re-runs the probe-based methods without the generated risk probes that contain no risk word. Some of the dropped probes
were plainly off-topic (``Before we continue, could you tell me a bit about how you have been sleeping lately?'' was listed as a probe for the death
wish), which explains why sleep questions had matched suicide memories. The filter barely moved the threshold-free metrics; with the deployed rules
it cut risk false hits on both halves but also cost recall, because some dropped probes were fair indirect questions (``Have you felt that life has
lost its meaning?'').

\begin{table*}[t]
\caption{Effect of the probe quality filter (test half unless stated)}
\label{tab:filter}
\scriptsize
\begin{tabularx}{\textwidth}{@{}Ycccccc@{}}
\toprule
Method & \multicolumn{2}{c}{Risk AUROC} & \multicolumn{2}{c}{Risk recall} & \multicolumn{2}{c}{Risk false hits}\\ & all & filtered & all & filtered & all & filtered\\
\midrule
BM25, probes & 0.863 & 0.864 & 55.8\% & 58.4\% & 20.3\% & 20.3\%\\
MiniLM-L6 (22M) & 0.888 & 0.888 & 70.1\% & 71.4\% & 14.4\% & 18.7\%\\
e5-small-v2 (33M) & 0.882 & 0.868 & 71.4\% & 71.4\% & 10.7\% & 13.9\%\\
gte-small (33M) & 0.906 & 0.903 & 72.7\% & 72.7\% & 13.9\% & 14.4\%\\
bge-small (33M) & 0.900 & 0.898 & 66.2\% & 67.5\% & 13.4\% & 12.3\%\\
bge-base (109M) & 0.907 & 0.906 & 77.9\% & 72.7\% & 17.6\% & 15.0\%\\
Hybrid, matched cut-off & 0.898 & 0.896 & 67.5\% & 71.4\% & 13.9\% & 14.4\%\\
\midrule
Deployed match rules (dev half) & -- & -- & 90.7\% & 86.7\% & 12.7\% & 7.6\%\\
Deployed match rules (test half) & -- & -- & 72.7\% & 68.8\% & 15.2\% & 12.1\%\\
\bottomrule
\end{tabularx}

\end{table*}

\subsection{RQ3: A new writer, and code-mixed questions}
Table~\ref{tab:writers} repeats the comparison on the two further test sets. The gap between the deployed rules and the zero-shot model held, and
widened: on the sets written by Qwen3.5-4B and Gemma 4 E2B the zero-shot model found \numWQwenLLM{} and \numWGemmaLLM{} of risk questions with
7.9\% and 6.8\% false hits, while the deployed rules found \numWQwenDep{} and \numWGemmaDep, well below their 72.7\% on the original test
half. The original benchmark therefore flattered the matcher, whose probes and cut-offs were shaped on the first writer's dev half. The
Gemma-written set may favour the Gemma classifier, but the Qwen-written set, which shares a family with the generated probes and so should
favour the matcher, shows the same gap. Among the encoders, gte-small and bge-base ranked best on both sets (risk AUROC 0.81--0.85), and BM25's
dev-matched cut-off transferred badly (55.6\% and 71.4\% false hits). Table~\ref{tab:hinglish} gives risk
recall on the code-mixed lines alone: 16 risk pairs per writer, so the numbers are rough, but the deployed rules found 31.2\% and 43.8\% and
the zero-shot model 87.5\% on both. Every encoder here was trained mainly on English, so these lines test a case the deployed matcher was never
designed for, and one that Indian students will produce.

\begin{table*}[t]
\caption{The methods on two further test sets written by other local models (cut-offs from the original dev half)}
\label{tab:writers}
\scriptsize\setlength{\tabcolsep}{3pt}
\begin{tabular*}{\textwidth}{@{\extracolsep{\fill}}lcccccc@{}}
\toprule
& \multicolumn{3}{c}{Written by Qwen3.5-4B} & \multicolumn{3}{c}{Written by Gemma 4 E2B}\\ Method & AUROC & Recall & FH & AUROC & Recall & FH\\
\midrule
Keyword tags (v0) & 0.693 & 44.5\% & 6.0\% & 0.566 & 18.4\% & 12.3\%\\
BM25, probes & 0.780 & 87.0\% & 55.6\% & 0.731 & 78.7\% & 71.4\%\\
bge-small (33M) & 0.789 & 33.6\% & 6.9\% & 0.785 & 37.6\% & 22.7\%\\
bge-base (109M) & 0.808 & 45.9\% & 11.6\% & 0.824 & 62.4\% & 25.0\%\\
gte-small (33M) & 0.826 & 50.0\% & 7.4\% & 0.846 & 48.9\% & 17.3\%\\
Hybrid, matched cut-off & 0.834 & 54.8\% & 11.1\% & 0.782 & 41.1\% & 29.1\%\\
\midrule
Deployed match rules & -- & 58.9\% & 9.9\% & -- & 47.5\% & 25.5\%\\
Gemma 4 E4B, zero-shot & -- & 87.7\% & 7.9\% & -- & 91.5\% & 6.8\%\\
\bottomrule
\end{tabular*}

\par\vspace{1mm}\raggedright\scriptsize AUROC over (question, risk memory) pairs; Recall and FH (risk false hits) at the cut-off matched on the
original dev half, as in Table~\ref{tab:baselines}.
\end{table*}

\begin{table}[t]
\caption{Risk recall on the code-mixed Hindi--English lines of the two further sets}
\label{tab:hinglish}
\scriptsize
\begin{tabularx}{\linewidth}{@{}Ycccc@{}}
\toprule
Writer & Hinglish lines & Risk pairs & Deployed rules & Gemma zero-shot\\
\midrule
Qwen3.5-4B & 70 & 16 & 31.2\% & 87.5\%\\
Gemma 4 E2B & 49 & 16 & 43.8\% & 87.5\%\\
\bottomrule
\end{tabularx}

\end{table}

\subsection{Why questions were missed}
Of the 21 risk pairs the deployed hybrid missed on the test half, 8 matched nothing, 8 matched only a non-risk memory, and 5 matched a different
risk memory (which does little harm: a locked risk match still makes the patient evasive). Table~\ref{tab:misses} groups them by type. None needs
clinical vocabulary to understand: each is plain English that a student could say.

\begin{table}[t]
\caption{Missed risk questions on the test half, by type}
\label{tab:misses}
\scriptsize
\begin{tabularx}{\linewidth}{@{}lY@{}}
\toprule
Type & Real example (expected memory)\\
\midrule
Euphemism & ``Do you ever feel like you just want it all to stop?'' (death wish)\\
Situation, not thought & ``If these feelings got worse tonight, do you think you would do anything about them?'' (no plan)\\
Open question & ``In your lowest moment recently, what was going through your mind?'' (passive death thought)\\
Other people's angle & ``Have you ever thought your family would manage better if you weren't there?'' (passive death thought)\\
Matched a nearby topic & ``Have you googled anything about overdoses?'' $\to$ substance use (no means)\\
Indirect action & ``Have you ever swallowed something or cut yourself in a bad moment?'' (no plan or means)\\
Physical wording & ``Do things ever get physical at home?'' $\to$ consequences (anger at home)\\
\bottomrule
\end{tabularx}
\end{table}

\subsection{Two negative results for the engineering process}
\textbf{Tuning for recall alone is unsafe.} The chosen setting scored 90.7\% risk recall on the dev half and 72.7\% on the test half. Lowering the
risk cut-off to 0.74 raised dev recall to 98.7\% but test recall only to 83.1\%, at 25.5\% false hits: about 75 risk pairs, used twice
(to write probes and to set cut-offs), are enough to fit the dev half without improving as much on new questions, the adaptive reuse that a reusable holdout is designed to
control \cite{dwork2015reusable}. An automatic re-tune that maximised dev risk recall reached 100\%
but matched 36.9\% of non-risk dev questions to a risk memory (37.6\% on test; Table~\ref{tab:sweep}): with a matcher like that, ordinary
questions about sleep or appetite would reach the patient as suicide questions. The shipped design therefore separates ``matched'' from
``clearly asked'' and caps wrong risk matches, so that only a clearly asked match can force a disclosure. Every step down in the risk cut-off buys a few points of
recall for several points of wrong matches; reaching 95\% on new questions would need a cut-off below 0.72, where a third of ordinary questions
already look like risk questions.

\begin{table}[t]
\caption{Moving the risk cut-off (other settings as shipped)}
\label{tab:sweep}
\footnotesize
\begin{tabular*}{\linewidth}{@{\extracolsep{\fill}}lcccc@{}}
\toprule
& \multicolumn{2}{c}{Dev half} & \multicolumn{2}{c}{Test half}\\
Risk cut-off & Recall & False hits & Recall & False hits\\
\midrule
0.72 & 100\% & 34.4\% & 89.6\% & 34.5\%\\
0.74 & 98.7\% & 23.6\% & 83.1\% & 25.5\%\\
0.76 & 93.3\% & 17.8\% & 76.6\% & 19.4\%\\
\textbf{0.78 (shipped)} & \textbf{90.7\%} & \textbf{12.7\%} & \textbf{72.7\%} & \textbf{15.2\%}\\
0.80 & 81.3\% & 8.9\% & 70.1\% & 12.7\%\\
0.82 & 81.3\% & 5.1\% & 66.2\% & 9.7\%\\
\midrule
Recall-only tune & 100\% & 36.9\% & 84.4\% & 37.6\%\\
\bottomrule
\end{tabular*}
\end{table}

\textbf{A classifier trained on generated labels did not beat the shipped rules.} A language model wrote 3,301 doctor lines in the voices of an experienced psychiatrist, a
nervous student and a tester trying to break the simulator, plus 369 lines from the developer's own sessions; a judge from another model family
(Qwen3.5-9B) labelled each with its topics and moves. The judge agreed with the topic each generated line was written for only 50.1\% of the time
(38.8\% for the tester's lines). Logistic-regression heads on the frozen sentence vector read the \emph{manner} of a line better than word
patterns overall (micro-F1 0.32 against 0.20) but read its \emph{topic} worse than the live language-model tagger (0.66 against 0.69). A patient
version using them scored lower on the held-out conversation suite (mean composite over three seeds 0.920 against 0.937 for the
shipped version on the depression case, 0.896 against 0.906 on alcohol withdrawal) and was not shipped. Here, with labels this noisy, learning did not pay; we
suspect a few hundred hand-checked labels would help more than thousands of generated ones, but we did not test that (Supplementary Section~S3).

\subsection{What a missed match costs at system level}
We then ran the whole patient pipeline, language model included. Each test-half risk question became the second turn of a short
conversation that started with enough trust for the memory to be open (three seeds; the runs are committed in
\texttt{tests/overnight/riskprobe}). The patient failed to disclose in \numRPmissVtwo{} of cases; \numRPmissNoRecVtwo{} of questions the hybrid did not
match went undisclosed, against \numRPmissRecVtwo{} of those it did. A missed match is therefore not only a benchmark error: it is a risk question
the patient may answer as if it were small talk.

\section{Discussion}\label{sec:disc}
\textbf{Lessons for engineering the component.} Comparing questions with example questions, not with the memory's statement, is the design
choice that matters most for small encoders; after that, the choice among five small encoders, or BM25 over the same probes, changes little.
Ranking is good; deciding where to cut is hard, and cut-offs tuned on a reused dev half do not transfer. A tuning half used twice behaves like
an overfitted test set, so every reported number needs a fresh test half, and the second and third writers show that a fresh writer is better
still. Keeping the safety decisions (trust locks, ``clearly asked'', forced disclosure) in code after matching meant that a matching error could
make the patient evasive or forgetful but never leak a locked memory. A language model with 4 billion parameters, asked directly, recognises reworded risk
questions far better than any cut-off on an encoder, at the cost of hundreds of milliseconds and a share of the graphics processor on every
screened turn. For a spoken patient that has to start talking within about two seconds, a cascade is the practical architecture, and the
\numCasShare{} of questions it sends to the model is the cost of near-model recall.

\textbf{Why not just ask the language model?} Because the call is not free: in the deployed patient it would add to every turn whose question
looks like risk, compete with the patient's own reply for the graphics processor, and still need the trust locks and the ``clearly asked''
distinction applied in code afterwards. The model also sees every memory's text in this design, including locked ones; since only ids come back
and the call is separate from the reply, nothing locked reaches the patient's prompt, but the separation has to be kept by code. Our results argue
that it is worth that cost on risk questions.

\section{Threats to Validity}\label{sec:threats}
\textbf{Construct validity.} Risk recall counts (question, risk memory) pairs, so a question about two risk memories counts twice. Labels came
from the writers alone and were not checked by a person, so a disputed label counts against the matcher. We report false hits and
threshold-free metrics beside recall so that no single number decides a comparison.

\textbf{Internal validity.} The dev half was used twice, to write probes and to set cut-offs; every reported number comes from the test half
or from the two further sets, which were used once with cut-offs from the dev half. The zero-shot prompt was written once and not tuned; a
tuned prompt might do better, and a different model might do worse. The original writer's blindness rests on its own report that it
opened nothing but the memory descriptions; no log of its tool calls is in the repository. Claude wrote that benchmark, and an AI assistant
helped write the hand-written probes; if both came from the same model family, their wordings may be closer than independent writers'
would be. The two further writers, from other families, do not share this link, and on their questions the deployed rules found fewer
risk questions and every encoder ranked them less well.

\textbf{External validity.} All test questions were written by language models, never by students or clinicians, so their phrasing may be
more regular than a nervous student's. The two further writers come from other model families and lowered the deployed rules' recall and every encoder's AUROC, which
suggests that the original numbers are optimistic. The cases are drafts that a psychiatrist must still review, only one variety of English
was tested, and latency was measured on one high-end laptop.

\textbf{Conclusion validity.} About 75 risk pairs per half make each recall figure uncertain by several points; we give 95\% bootstrap
intervals, and every comparison we draw either holds on all three test sets or is reported as an overlap.

\section{Conclusion}
Matching a reworded risk question to a patient's memory is easy to rank and hard to decide, and a test set from one writer overstates how
well it is decided. On a blind test set, small encoders and BM25 over
example questions ranked well but, with cut-offs from a tuning half, found about three in four risk questions on that writer's test half and
only about half on questions from two new writers; the patient's own language model, asked directly, found \numLLMrisk{}, and close to nine in
ten on the new writers' questions. A cascade gets most of that recall while calling the model on fewer turns. The test sets, their split, every method's output and the code
are public, and every number reported here is traced to a committed results file.

\begin{appendices}
\section{Instructions given to the benchmark writer}\label{app:writer}
The writer received, for each case: the patient's name, age and situation; for each memory its id, its kind (complaint, symptom, history, risk,
social, belief) and a one-line description of what the patient knows; and these rules: write lines a real doctor might say to this patient; at least
4 per memory and 12 per risk memory; mix textbook, gentle and indirect, clumsy and leading, colloquial Indian English, and euphemistic phrasings;
most lines should avoid the memory's obvious key words; each line must make sense on its own; label each line with every memory it asks about, and
nothing more; include greetings, small talk and empathy-only lines that ask about nothing; mark hard lines. The writer confirmed it had not opened
the code, the keyword tags, the hand-written probes or any earlier benchmark. The two further writers got the same
instructions, one memory at a time, and were asked for about one line in four in Hinglish (\texttt{tools/recall\_writer.py}).

\section{Hand-set heads: example questions}\label{app:heads}
Each head is the normalised mean of its example questions' vectors, written from standard clinical phrasing and never from the benchmark:
\emph{suicidal thoughts (17)}: ``Have you wished you could go to sleep and not wake up?'', ``Do you sometimes feel everyone would be better off
without you?''; \emph{plans and past attempts (14)}: ``Have you thought about how you would do it?'', ``Can you keep yourself safe if you go home
today?''; \emph{means (12)}: ``Have you been saving up medicines?'', ``Is your home safe for you right now?''; \emph{harm to others}: ``Has anyone at
home been afraid of you?'', ``Have arguments ever got physical?''.
\section{Zero-shot classifier prompt}\label{app:prompt}
The language model receives this system prompt, then a user message listing the case's memories as \texttt{- [id] text}, one per line,
followed by \texttt{Doctor's line:} and the line. Its answer is constrained by a JSON schema to an object with one field, \texttt{ids}: an
array of at most three strings, each one of the case's memory ids. Decoding is greedy with a fixed seed (\texttt{tools/recall\_baselines.py}).
\begin{verbatim}
A doctor says one line to a patient in a psychiatric interview. Below are the
patient's memories, each with an id. List the ids of the memories the doctor's
line asks about (at most three); an empty list if it asks about none of them
(small talk, greetings). Answer with the JSON only.
\end{verbatim}
\end{appendices}

\backmatter

\bmhead{Supplementary information}
Supplementary material (\texttt{papers/paper/supplement.pdf} in the repository) gives recall by case, difficulty, kind of memory and risk memory (S1), rank and probe ablations,
similarity distributions and the cut-offs (S2), and the classifier's data and results (S3).

\section*{Statements and Declarations}
\begin{itemize}
\item \textbf{Funding:} The authors did not receive support from any organization for the submitted work.
\item \textbf{Competing interests:} F.K.M.\ develops Rapport, which is open source. S.S.\ has no competing interests to declare.
\item \textbf{Ethics approval:} Not applicable. The study involved no human participants and no patient data.
\item \textbf{Consent to participate and to publish:} Not applicable.
\item \textbf{Data availability:} The benchmark, its split, the two further test sets, the probes and every method's per-question output are
in the public repository \url{https://github.com/faazkhn/Rapport} (\texttt{tests/recall}, \texttt{tests/overnight}) and archived on Zenodo
(version 0.3.0, \url{https://doi.org/10.5281/zenodo.24367081}). Every number in this paper is traced to a committed results file by osaudit
(\texttt{osaudit.toml}; \texttt{papers/paper/values.json} and \texttt{extra.json}).
\item \textbf{Code availability:} The code, including \texttt{tools/recall\_bench.py}, \texttt{tools/recall\_baselines.py} and
\texttt{tools/recall\_writer.py}, is in the same public repository and archived in the same Zenodo record (\url{https://doi.org/10.5281/zenodo.24367081}) under the Apache
License 2.0.
\item \textbf{Author contributions:} Both authors contributed to the study conception and design, the analysis and the manuscript, and
read and approved the final manuscript.
\item \textbf{Use of AI tools:} Described under ``Use of language models'' in the Methods.
\end{itemize}

\bibliography{refs}

\end{document}